\documentclass[a4paper, 12pt]{article}
\usepackage[utf8]{inputenc}
\usepackage[a4paper,left=20mm,right=20mm, top=20mm,bottom=20mm,bindingoffset=0cm]{geometry}
\usepackage{cmap}
\usepackage[colorlinks=true, urlcolor=blue]{hyperref}
\usepackage[warn]{mathtext}
\usepackage[T2A,OT6,T1]{fontenc}
\usepackage[english]{babel} 
\usepackage{amsfonts,amssymb,amsmath,amsthm}
\usepackage{braket}
\usepackage{mathrsfs}
\usepackage{mathtools}
\usepackage{graphicx}
\usepackage[dvipsnames,table]{xcolor}
\usepackage{stmaryrd}
\usepackage{epigraph}
\usepackage{listings}

\usepackage{tikz}
\usepackage{pgfplots}
\usepackage{tikz-cd}

\allowdisplaybreaks

\makeatletter
\let\@fnsymbol\@arabic
\makeatother

\makeatletter

\def\env@sqcases{%
	\let\@ifnextchar\new@ifnextchar
	\left\lbrack
	\def\arraystretch{1.2}%
	\array{@{}l@{\quad}l@{}}%
}
\makeatother

\newtheorem{theorem}{Theorem}
\newtheorem*{theorem*}{Theorem}
\newtheorem{lemma}[theorem]{Lemma}
\newtheorem*{lemma*}{Lemma}

\newtheorem*{statement*}{Statement}
\newtheorem{corollary}[theorem]{Corollary}
\newtheorem*{corollary*}{Corollary}

\newtheorem*{remark*}{Remark}

\newtheorem*{axiom*}{Axiom}
\newtheorem{proposition}[theorem]{Proposition}
\newtheorem*{proposition*}{Proposition}

\theoremstyle{definition}

\newtheorem*{definition*}{Definition}

\definecolor{mygreen}{rgb}{0,0.6,0}
\definecolor{mygray}{rgb}{0.5,0.5,0.5}
\definecolor{mymauve}{rgb}{0.58,0,0.82}
\lstdefinestyle{Python}{
  basicstyle=\footnotesize\ttfamily,
  breaklines=true,
  captionpos=b,
  commentstyle=\color{mygreen},
  extendedchars=true,
  keepspaces=true,
  keywordstyle=\color{blue},
  language=Python,
  numbers=left,
  mathescape,
  morekeywords={*, function, from, to, true, false},
  numbersep=5pt,
  numberstyle=\tiny\color{mygray},
  rulecolor=\color{black},
  showspaces=false,
  showstringspaces=false,
  stringstyle=\color{mymauve},
  tabsize=4,
  xleftmargin=0.2\textwidth,
  xrightmargin=0.2\textwidth
}
\numberwithin{theorem}{section}
\numberwithin{figure}{section}

\newcommand{\ZZ}{\mathbb{Z}}

\newcommand{\CC}{\mathbb{C}}

\def\geq{\geqslant}
\def\leq{\leqslant}

\title{Divergence of the Witten--Kontsevich generating series via the DVV equation}
\author{Andrei Dmitrenko\thanks{Faculty of Mathematics, HSE University, Moscow, Russia. Email: \texttt{dmitrenko.ett@gmail.com}}}
\date{}

\begin{document}
    \maketitle

    \begin{abstract}
        We study the convergence of the Witten--Kontsevich generating series $F(t_0,t_1,\ldots)$ of intersection numbers of $\psi$-classes on the compactified moduli spaces $\overline{\mathcal{M}}_{g,n}$. After setting all but finitely many variables to zero, the resulting series converges in a neighborhood of the origin if and only if the remaining variables belong to $\{t_0,t_1\}$. This result follows from a stronger theorem of Guo, Yang, and Zagier~\cite{GYZ}; here we give a short direct proof via the DVV equation and obtain an explicit lower bound for the relevant intersection numbers. A related divergence result for the corresponding formal solution of the KdV hierarchy was obtained by Domrin and Domrina~\cite{D} using a different method.
    \end{abstract}

    \section{Introduction}

    Denote by $\mathcal{M}_{g, n}$ the \textit{moduli space of smooth compact connected stable complex curves} of genus $g$ with $n$ distinct labeled marked points, regarded as a complex orbifold. The stability condition simply means that the inequality $\chi = 2 - 2g - n < 0$ holds ($\chi$ denotes the Euler characteristic of a punctured curve). The complex dimension $\dim\mathcal{M}_{g, n}$ equals $3g - 3 + n$.

    We denote by $\overline{\mathcal{M}}_{g, n}$ the \textit{Deligne--Mumford compactification} of $\mathcal{M}_{g,n}$. It is obtained by adding certain singular curves to the moduli space --- curves whose only singularities are nodes, i.e., singularities locally isomorphic to $xy=0$, none of which coincide with any of the marked points. The stability condition requires every connected component of the normalization, with the marked points and the preimages of the nodes removed, to have negative Euler characteristic.

    The cohomology class $\psi_i$ on $\overline{\mathcal{M}}_{g, n}$ is defined as the first Chern class of a line bundle $\mathscr{L}_i$ over $\overline{\mathcal{M}}_{g, n}$. The fiber of $\mathscr{L}_i$ over a marked curve $(C; x_1, \ldots, x_n)$ is $T^*_{x_i}C$.

    Integrals of the form
    $$
        \int\limits_{\overline{\mathcal{M}}_{g, n}} \psi_1^{d_1} \psi_2^{d_2} \cdots \psi_n^{d_n}, \text{ where } d_1, \ldots, d_n \in \ZZ_{\geq 0}
    $$
    are called the \textit{intersection numbers} of $\psi$-classes (or the \textit{correlators}, highlighting the connection to the theory of quantum gravity) and will subsequently be denoted by $\langle \tau_{d_1} \tau_{d_2} \ldots \tau_{d_n} \rangle_g$ with $g$ sometimes omitted when clear from the context. The correlators are symmetric in their insertions, since permuting the marked points preserves the intersection numbers. The correlator is taken to be zero if the \textit{dimension condition} $d_1 + d_2 + \cdots + d_n = 3g - 3 + n$ or the stability condition is not satisfied.

    The following ``multiplicative'' shorthand will also be used frequently: $\tau_n^k \coloneqq \underbrace{\tau_n \ldots \tau_n}_{k \text{ times}}$.
    All correlators are nonnegative rational numbers, as follows from the recursion recalled in Section~\ref{sect:convergence}; see also~\cite[Section~1]{DGZZ}.

    All intersection numbers can be packaged into a formal \textit{generating series}:
    $$
        F(t_0, t_1, t_2, \ldots) = \sum\limits_{\substack{g \geq 0, \, n \geq 1 \\ 2 - 2g - n < 0}} \sum\limits_{d_1, \ldots, d_n \geq 0} \langle \tau_{d_1} \ldots \tau_{d_n} \rangle_g \frac{t_{d_1} \ldots t_{d_n}}{n!}.
    $$

    \begin{remark*}
        Motivated by two-dimensional quantum gravity, Witten conjectured in~\cite{W} that $Z = \exp(F)$ is a $\tau$-function of the Korteweg--de Vries (KdV) hierarchy. In particular, $w = \partial^2 F / \partial t_0^2$ satisfies the KdV equation
        $$
            \frac{\partial w}{\partial t_1} = w\frac{\partial w}{\partial t_0} + \frac{1}{12}\frac{\partial^3 w}{\partial t_0^3}.
        $$
        Kontsevich proved this conjecture in~\cite{K} by expressing the intersection numbers in terms of ribbon graphs and relating the resulting generating function to the matrix Airy integral. The Virasoro constraints on $Z$ are equivalent to the condition that $Z$ is a KdV $\tau$-function satisfying the string equation~\cite{DVV}. Their correlator form, the DVV equation, is the main tool used below.
    \end{remark*}

    In Section~\ref{sect:convergence} we study the convergence of coordinate specializations of the formal series $F$ to finitely many variables. We omit variables set to zero from the notation. Thus, for example, $F(t_0, t_2)$ denotes $F(t_0, 0, t_2, 0, 0, \ldots)$.

    We apply the DVV equation to a suitably chosen sequence of correlators and discard nonnegative terms to obtain a recursive inequality. Iterating this inequality, we obtain rapidly growing lower bounds for the correlators of the form $\langle\tau_n^b\rangle_g$, showing that the radius of convergence of $F(t_n)$ is zero for every $n \geq 2$. Thus, the only convergent coordinate specializations in finitely many variables involve only $t_0$ and $t_1$, and $F(t_0, t_1)$ is analytic for all $t_0 \in \CC$ and $|t_1| < 1$ as recalled in Section~\ref{subsect:t0t1}. All other coordinate specializations are divergent in the sense that the resulting series does not converge in any open neighborhood of the origin.

    Domrin and Domrina~\cite[Assertion~2]{D} proved that, for every fixed nonzero $t_0$, the specialization of $w=\partial^2 F/\partial t_0^2$ to the variables $t_0$ and $t_n$ has zero radius of convergence in $t_n$ for every $n\geq 2$. In contrast, we establish the divergence of the generating series $F$ along each higher coordinate axis, with all other variables, including $t_0$, set to zero.

    The divergence result also follows from the uniform large genus asymptotics of Guo, Yang, and Zagier~\cite[Theorem~1 and Equation~(17)]{GYZ}. For fixed $n\geq 2$, let $b\to\infty$ through positive integers for which $g=1+(n-1)b/3$ is integral. Their theorem gives
    $$
        \frac{\langle\tau_n^b\rangle_g}{b!}
        =\left(\frac{1}{\pi}+O(g^{-1})\right)
        \frac{3^{2g-2+b}(2g-3+b)!}{2^{2g}((2n+1)!!)^b b!}.
    $$
    By Stirling's formula, the logarithm of this expression is $2g\log b+O(b)$, so its $b$-th root tends to infinity. Our approach provides a substantially simpler and more direct proof.

    \subsection*{Acknowledgements}
    The author is grateful to his supervisor Alexandr Buryak for suggesting the problem and his attention to this work.

    \section{Study of convergence} \label{sect:convergence}
    We recall the correlator identities relevant to our argument. It is possible to write them down in the form of differential equations (hence the nomenclature), but it is more convenient for our purposes to use them as recursive relations for the coefficients.

    \begin{lemma*}[String equation]
        $$
            \langle \tau_0 \tau_{d_1} \ldots \tau_{d_n}\rangle_g = \sum\limits_{\substack{1 \leq i \leq n\\d_i \geq 1}} \langle \tau_{d_1} \ldots \tau_{d_i - 1} \ldots \tau_{d_n} \rangle_g,
        $$
        with a single exception, which also serves as an initial condition: $\langle \tau_0^3 \rangle_0 = 1 \neq 0$.
    \end{lemma*}

    \begin{lemma*}[Dilaton equation]
        $$
            \langle \tau_1 \tau_{d_1} \ldots \tau_{d_n} \rangle_g = (2g - 2 + n) \langle \tau_{d_1} \ldots \tau_{d_n} \rangle_g,
        $$
        with a single exception, which also serves as an initial condition: $\langle \tau_1 \rangle_1 = 1/24 \neq 0$.
    \end{lemma*}

    These identities are the two lowest Virasoro constraints in correlator form; see~\cite[Section~1]{DGZZ}.

    \begin{lemma*}[Dijkgraaf--Verlinde--Verlinde equation (DVV)]
        For $d \geq 2$, $d_1, \ldots, d_s \geq 0$, and $2g-2+(s+1)>0$,
        \begin{align*}
            \langle \tau_d \tau_{d_1} \ldots \tau_{d_s} \rangle_g
            = \frac{1}{(2d+1)!!} &\Biggl[
            \sum\limits_{j=1}^{s} \frac{(2d+2d_j-1)!!}{(2d_j-1)!!}
            \left\langle \tau_{d+d_j-1} \prod\limits_{i \neq j} \tau_{d_i} \right\rangle_g\\
            + \frac{1}{2} &\sum\limits_{\substack{a+b=d-2\\a,b \geq 0}}
            (2a+1)!!(2b+1)!!
            \langle \tau_a \tau_b \tau_{d_1} \ldots \tau_{d_s} \rangle_{g-1}\\
            + \frac{1}{2} &\sum\limits_{\substack{a+b=d-2\\a,b \geq 0}}
            (2a+1)!!(2b+1)!!
            \sum\limits_{\substack{I \sqcup J = \{1, \ldots, s\}\\0 \leq h \leq g}}
            \left\langle \tau_a \prod\limits_{i \in I} \tau_{d_i} \right\rangle_h
            \left\langle \tau_b \prod\limits_{j \in J} \tau_{d_j} \right\rangle_{g-h} \,
            \Biggr].
        \end{align*}
        Here $(-1)!! \coloneqq 1$, correlators of negative genus are taken to be zero, and the last sum runs over ordered partitions $I \sqcup J$ for which both correlators are stable:
        $$
            2h-2+(|I|+1)>0, \qquad 2(g-h)-2+(|J|+1)>0.
        $$
    \end{lemma*}
    The DVV equation is the correlator form of the remaining Virasoro constraints; see~\cite[Equation~(1)]{DGZZ}. Every nonzero correlator on its right-hand side has either smaller genus or the same genus and fewer insertions. Together with the string and dilaton equations and their initial values, it determines all intersection numbers recursively and shows their nonnegativity.

    We will also use the following one-point formula.
    \begin{lemma*}[One-point correlator formula]
        For all $g \geq 1$,
        $$
            \langle \tau_{3g-2} \rangle_g = \frac{1}{24^g g!}.
        $$
    \end{lemma*}
    See~\cite[Equation~(4)]{DGZZ}.

    \subsection{Variables \texorpdfstring{$t_0,t_1$}{t0, t1}} \label{subsect:t0t1}
    The dimension condition for $\langle\tau_0^k\tau_1^l\rangle_g$ gives $3g-3+k=0$, so only $(g,k)=(0,3)$ and $(1,0)$ contribute. The familiar formulas, obtained by the dilaton equation (see~\cite[Section~1]{DGZZ}), are
    $$
        \langle\tau_0^3\tau_1^l\rangle_0=l!\quad(l\geq 0),
        \qquad \langle\tau_1^l\rangle_1=\frac{(l-1)!}{24}\quad(l\geq 1).
    $$
    Consequently,
    $$
        F(t_0,t_1)=\frac{t_0^3}{6(1-t_1)}-\frac{1}{24}\log(1-t_1),
    $$
    which converges for all $t_0\in\CC$ and $|t_1|<1$, where the branch of the logarithm vanishes at $t_1=0$.

    \subsection{Variables \texorpdfstring{$t_n$ for $n\geq 2$}{tn for n >= 2}} \label{subsect:tn}
    Consider a correlator of the form $\langle \tau_n^b \rangle_g$, where $n \geq 2$ is fixed and $b \geq 1$. The dimension condition reads $3g - 3 + b = n \cdot b \implies (n-1)b = 3g-3$. Thus, the only potentially nonzero correlators occur when $3 \mid (n-1)b$, in which case
    $$
        g = 1 + \frac{(n-1)b}{3}.
    $$

    It is convenient to work with correlators having one distinguished insertion and several copies of $\tau_n$. Fix an admissible $b$ and the corresponding genus $g$, and set
    $$
        d_k \coloneqq (b-k+1)(n-1)+1, \qquad T_k \coloneqq \langle \tau_{d_k} \tau_n^{k-1} \rangle_g, \qquad 1 \leq k \leq b.
    $$
    Note that
    $$
        T_1 = \langle \tau_{3g-2} \rangle_g, \qquad T_b = \langle \tau_n^b \rangle_g.
    $$

    We now derive a recursive inequality for $T_k$.
    \begin{lemma} \label{lem:tn-dvv-recurrence}
        \begin{equation} \label{eq:tn-dvv-recurrence}
            T_k \geq (k-1) \frac{(2d_{k-1}+1)!!}{(2d_k+1)!!(2n-1)!!} T_{k-1} \qquad (2 \leq k \leq b).
        \end{equation}
    \end{lemma}
    \begin{proof}
        Apply the DVV equation with $d = d_k$ and $s = k-1$, taking all remaining insertions to be $\tau_n$. Since all correlators are nonnegative, we obtain a lower bound by retaining only the first sum on the right-hand side, indexed by $j = 1, \ldots, s$, together with the prefactor $1/(2d+1)!!$. All $k-1$ terms in this sum are equal, so
        $$
            T_k \geq \frac{k-1}{(2d_k+1)!!} \frac{(2d_k+2n-1)!!}{(2n-1)!!} \langle \tau_{d_k+n-1} \tau_n^{k-2} \rangle_g.
        $$
        The equality $d_k+n-1 = d_{k-1}$ gives the claimed inequality.
    \end{proof}

    \begin{proposition} \label{prop:tn-correlator-bound}
        For every $n \geq 2$ and $b \geq 1$ satisfying $3 \mid (n-1)b$, we have
        \begin{equation} \label{eq:tn-correlator-bound}
            \langle \tau_n^b \rangle_g \geq \frac{(b-1)!(6g-3)!!}{(2n+1)!!((2n-1)!!)^{b-1}24^g g!}, \qquad g = 1 + \frac{(n-1)b}{3}.
        \end{equation}
    \end{proposition}
    \begin{proof}
        Repeated application of Lemma~\ref{lem:tn-dvv-recurrence} yields
        $$
            T_b \geq \prod_{k=2}^{b} \left((k-1)\frac{(2d_{k-1}+1)!!}{(2d_k+1)!!(2n-1)!!}\right)T_1
            = \frac{(b-1)!}{((2n-1)!!)^{b-1}}\frac{(2d_1+1)!!}{(2d_b+1)!!}T_1.
        $$
        Indeed, all intermediate double factorials cancel. Since $d_b = n$ and $d_1 = b(n-1)+1 = 3g-2$, the one-point correlator formula stated above gives the claimed estimate. For $b=1$, the product is empty and the estimate is an equality.
    \end{proof}

    \begin{corollary} \label{cor:tn-coefficient-growth}
        For every fixed $n \geq 2$,
        $$
            \left( \frac{\langle \tau_n^b \rangle_g}{b!} \right)^{1/b} \to +\infty
        $$
        as $b \to \infty$ through the positive integers satisfying $3 \mid (n-1)b$, with $g = 1 + (n-1)b/3$.
    \end{corollary}
    \begin{proof}
        Proposition~\ref{prop:tn-correlator-bound} yields the following lower bound:
        \begin{equation} \label{eq:tn-coefficient-bound}
            \frac{\langle \tau_n^b \rangle_g}{b!} \geq \frac{(6g-3)!!}{b(2n+1)((2n-1)!!)^b24^g g!}.
        \end{equation}
        Using the identity
        $$
            (6g-3)!! = \frac{(6g-2)!}{2^{3g-1}(3g-1)!}
        $$
        and Stirling's formula, we obtain
        \begin{align*}
            \log \frac{(6g-3)!!}{24^g g!}
            &= \log((6g-2)!) - \log((3g-1)!) - \log(g!) - (3g-1)\log 2 - g\log 24\\
            &= 2g\log g + O(g).
        \end{align*}
        Since $n$ is fixed and $g = 1 + (n-1)b/3$, it follows that
        $$
            \log\frac{(6g-3)!!}{b(2n+1)((2n-1)!!)^b24^g g!}
            =2g\log g+O(b)=\frac{2(n-1)}{3}b\log b+O(b).
        $$
        Here the constants implicit in $O(b)$ may depend on the fixed index $n$. Taking logarithms in inequality~\eqref{eq:tn-coefficient-bound} and dividing by $b$, we conclude
        $$
            \frac{1}{b}\log \left( \frac{\langle \tau_n^b \rangle_g}{b!} \right)
        \geq \frac{2(n-1)}{3}\log b + O(1) \to +\infty.
        $$
        Exponentiating gives the claimed result.
    \end{proof}

    By the dimension condition,
    $$
        F(t_n) = \sum\limits_{\substack{b \geq 1\\(n-1)b/3 \in \ZZ}} \frac{\langle \tau_n^b \rangle_{1+(n-1)b/3}}{b!} t_n^b.
    $$

    \begin{theorem} \label{thm:divergence-tn}
        The single-variable series $F(t_n)$ has radius of convergence zero for every $n \geq 2$. Consequently, the specialization of $F$ to any finite subset of variables containing at least one variable with index $\geq 2$ has no neighborhood of the origin on which it converges.
    \end{theorem}
    \begin{proof}
        The result follows immediately from Corollary~\ref{cor:tn-coefficient-growth}.
    \end{proof}

\end{document}